\documentclass[11pt,a4paper]{article}
\usepackage[margin=25mm]{geometry}
\usepackage{authblk}

\newcommand{\keywords}[1]{\par\medskip\noindent\textbf{Keywords:} #1\par}
\usepackage[T1]{fontenc}
\usepackage[utf8]{inputenc}
\usepackage{mathptmx}
\usepackage{amsmath}
\usepackage{graphicx}
\usepackage{siunitx,setspace,placeins}
\DeclareSIUnit\angstrom{\text{\AA}}
\usepackage[font=small,labelfont=bf,labelsep=period]{caption}
\usepackage[numbers,square,sort&compress]{natbib}
\usepackage[hidelinks]{hyperref}
\title{Chemical Control of Competing Electronic Orders through Dilute Chain Substitution in ZrTe$_3$}

\author[1]{Omar~Abdul-Aziz}
\author[1,2,3]{Alexander~B\"ader}
\author[1]{Danilo~Comini}
\author[1]{Anirudh~Machathi}
\author[4]{Daniel~Wolverson}
\author[1,2,3]{Felix~L\"upke}
\author[1,*]{Paul~H.~M.~van~Loosdrecht}
\author[1,*]{Hamoon~Hedayat}

\affil[1]{II. Physikalisches Institut, Universit\"at zu K\"oln, Z\"ulpicher Stra{\ss}e 77, 50937 K\"oln, Germany}
\affil[2]{Peter Gr\"unberg Institute (PGI-3), Forschungszentrum J\"ulich, 52425 J\"ulich, Germany}
\affil[3]{J\"ulich Aachen Research Alliance, Fundamentals of Future Information Technology, 52425 J\"ulich, Germany}
\affil[4]{Department of Physics and Centre for Photonics and Photonic Materials, University of Bath, Bath BA2 7AY, United Kingdom}
\affil[*]{Corresponding authors: \href{mailto:pvl@ph2.uni-koeln.de}{pvl@ph2.uni-koeln.de}; \href{mailto:hedayat@ph2.uni-koeln.de}{hedayat@ph2.uni-koeln.de}}
\date{}

\begin{document}
\maketitle

\begin{abstract}
Chemical enhancement of superconductivity in quantum materials typically relies on suppressing competing electronic orders, potentially sacrificing their collective functionalities. In ZrTe$_3$, substitution of only 0.5\% of the Te atoms by Se produces a diamagnetic onset near \SI{4}{K}, more than three times the bulk transition temperature of the parent, and macroscopic superconducting shielding at \SI{3}{K}, where pristine single crystals exhibit only filamentary superconductivity. Atomic-scale imaging and first-principles calculations indicate preferential substitution on the chains hosting the charge-density wave (CDW), yet the CDW retains its spatial periodicity, electronic gap signatures, and phase correlations over several periods. Ultrafast spectroscopy on the same crystal exhibiting enhanced shielding reveals a coherent \SI{0.5}{THz} CDW amplitude mode whose characteristic softening temperature decreases by only approximately 10\%. Such a reduction predicts merely a 5-6\% enhancement of the superconducting transition temperature within a homogeneous partial-gapping model at fixed gapped fraction and intrinsic pairing scale. Instead, the experimental findings favor enhanced coupling between pre-existing superconducting filaments. These results identify dilute, sublattice-selective chemical substitution as a promising materials-design strategy for enhancing macroscopic superconductivity through coherence engineering while retaining optically accessible collective excitations of a competing electronic order.
\end{abstract}

\keywords{competing electronic orders; superconductivity; charge-density waves; chemical substitution; collective modes; ultrafast spectroscopy; quantum materials}

\section{Introduction}

Competing electronic orders are common in quantum materials, and materials design aims to control their balance chemically. Superconductivity and a charge-density wave (CDW) in the same metal compete for the electronic states at the Fermi level \cite{Bilbro1976}, and superconductivity is therefore usually strengthened by suppressing the CDW with pressure or chemical modification \cite{Yomo2005,Zhu2016}. A CDW, however, has two attributes that can respond differently. Its amplitude determines the gap, and the coherence of its phase over long distances constitutes the long-range order; the amplitude mode and the phase mode are the corresponding collective excitations \cite{LeeRice1979,Littlewood1981}. Crystal impurities can pin the phase and limit its coherence at concentrations at which the local amplitude is largely unchanged \cite{ImryMa1975,FukuyamaLee1978,LeeRice1979}. Which of the two attributes limits superconductivity is not settled in general, and the answer also depends on what limits the superconducting transition itself. In conventional superconductors, the transition temperature is set by pairing, whereas in superconductors with a small phase stiffness it is set by the onset of phase coherence, below a pairing temperature that can be considerably higher \cite{EmeryKivelson1995}. In 2H-NbSe$_2$, a conventional superconductor, electron irradiation suppresses the long-range CDW order while short-range order remains, and the superconducting transition temperature first increases marginally and then decreases \cite{Cho2018}. In a stripe-ordered cuprate, in which superconductivity appears within the planes well above the bulk transition, irradiation raises the bulk transition temperature by up to a factor of 1.5, an increase that has been ascribed to restored Josephson coupling between the planes \cite{Leroux2019}.

Separating the two attributes of a CDW requires the temperature at which its amplitude forms and the temperature at which its phase becomes coherent. The CDW gap provides an electronic energy scale associated with local CDW formation: in weak-coupling mean-field theory, twice the gap is 3.5 times the thermal energy at the transition, whereas in quasi-one-dimensional conductors, fluctuations lower the ordering temperature well below the mean-field value, so that the ratio is several times larger \cite{LeeRiceAnderson1973}. The softening of the amplitude mode provides a characteristic temperature associated with CDW ordering: on warming, the mode frequency decreases as the order weakens toward the ordering temperature \cite{Hu2015,Yue2023}, whereas its low-temperature frequency is an insensitive measure of the strength of the instability \cite{LeeRiceAnderson1974}. The amplitude mode can also be excited and detected optically \cite{Yue2023,Kumbhakar2026}, and in 2H-NbSe$_2$, a CDW superconductor established as a component of van der Waals heterostructures \cite{Xi2015,Xi2016,Cao2015,Kezilebieke2020,Lupke2020,Wu2022, Jin2024,Jin2026}, the mode couples to the superconducting condensate \cite{Sooryakumar1980,Littlewood1981,Measson2014,Grasset2018}, which suggests a route to the optical control of superconductivity.

In ZrTe$_3$, both orders have been associated with the same atomic chains, and both appear locally above the temperature at which they become coherent across the crystal. Its monoclinic layers consist of columns of ZrTe$_6$ trigonal prisms along $b$, with Te2 and Te3 forming chains along $a$ and Te1 at the prism apex (Figure~\ref{fig:structure}a,b) \cite{Stowe1998,Geremew2018}. The Te $5p$ states of the chains form quasi-one-dimensional Fermi-surface sheets that coexist with more three-dimensional states \cite{Stowe1998,Yokoya2005}, and momentum-selective electron-phonon coupling gaps parts of these sheets below the CDW transition at \SI{63}{K}, at which a modulation with a wave vector of about $(0.07a^*,0,0.33c^*)$ develops \cite{Zhu2016,Hu2015,Diego2026}. A pseudogap opens on the same sheets well above this temperature \cite{Yokoya2005}, and short-range modulations whose phase is pinned by impurities persist above it \cite{Liu2021}, as expected for a quasi-one-dimensional CDW, whose amplitude forms on the chains before the coupling between the chains establishes long-range order \cite{LeeRiceAnderson1973}. Superconductivity develops in the same two steps. Below 3.5 to \SI{5}{K}, depending on the crystal and the criterion, a resistive transition occurs without a diamagnetic response, which identifies this superconductivity as filamentary \cite{Yamaya2012,Tsuchiya2017,Nomura2021}; bulk superconductivity appears only at lower temperatures, at most \SI{2.5}{K}, with a specific-heat anomaly at \SI{1.17}{K} preceded by an extended fluctuation tail \cite{Yamaya2012,Nomura2021,Zhu2016}. The filaments have been ascribed to local pairs on the Te chains and proposed as precursors of the bulk superconducting state \cite{Yamaya2012,Tsuchiya2017}. Nomura et al.\ \cite{Nomura2021} found that a higher growth temperature of the crystal lowers the CDW temperature and raises the bulk transition temperature, whereas the transition temperature of the filaments shows no clear change. They concluded that the filaments, which they place on the quasi-one-dimensional sheets, are unrelated to the bulk superconducting state of pristine crystals, which they place on the three-dimensional Fermi surface. In either case, superconductivity associated with the chains appears at 3.5 to \SI{5}{K}, well above the bulk transition, and, in crystals grown at different temperatures, this temperature does not follow the CDW temperature.

In ZrTe$_{3-x}$Se$_x$, superconductivity strengthens as the long-range order of the CDW is lost. With increasing Se content, the temperature of the resistive CDW anomaly decreases from \SI{63}{K} to 45 and \SI{32}{K} at $x=0.01$ and 0.02, and the anomaly vanishes near $x=0.03$, while the bulk superconducting transition rises to \SI{4.4}{K} near $x=0.04$ and remains near \SI{4}{K} up to $x=0.07$ \cite{Zhu2016}, close to the onset of the filamentary transition of the parent. Signatures of the CDW nevertheless remain. Raman lines associated with the CDW persist at Se contents at which the resistive anomaly is absent, which led Zhu et al.\ to propose that Se perturbs the long-range phase coherence of the CDW rather than the nesting \cite{Zhu2016}. Photoemission finds a gap in the quasi-one-dimensional band at $x=0.04$, where long-range CDW order is absent \cite{Hoesch2019}; optical spectroscopy shows the long-range CDW giving way to short-range CDW segments as the Se content increases \cite{Chinotti2018}; diffraction distinguishes a disorder-perturbed CDW from the pristine one already in the parent \cite{Yue2020}; and at nominal $x=0.015$, photoemission resolves momentum-dependent CDW gaps together with indications of weakened CDW coherence \cite{Zhang2025}. Raman scattering, optical spectroscopy and photoemission thus show that Se weakens the long-range order of the CDW while a gap persists. Te deficiency, Hf substitution and the intercalation of Cu, Ni, Tb or Ru have also been studied \cite{Zhu2011,Lei2011,Ganose2018,deFaria2024,Nogueira2026,Wang2023,Manna2026,Ishikura2025,Liu2022,Ainouche2026}, and the routes that produce superconductivity reach a similar range of transition temperatures, independent of the respective CDW temperatures (Section~\ref{sec:model}). Because bulk superconductivity already coexists with the CDW in the parent, the open question is not whether the two orders can coexist but to what extent the CDW must be disrupted to strengthen superconductivity: whether dilute substitution can extend macroscopic superconducting shielding into the temperature range of the filamentary transition of the parent while the CDW retains its spatial correlations and its collective dynamics. Answering this question requires determining the site of the substituent, its effect on the CDW modulation, and the gap size, the ordering temperature and the collective dynamics of the CDW at one composition at which superconductivity is already enhanced; the amplitude mode has previously been characterized only in the pristine compound \cite{Yue2023}.

We examine this question in ZrTe$_{2.985}$Se$_{0.015}$, one Se per 200 Te atoms, a composition at which the resistive CDW anomaly persists. Magnetization and time-resolved reflectivity on the same crystal show macroscopic superconducting shielding below about \SI{4}{K} together with a coherent CDW amplitude mode. STM and first-principles calculations indicate that Se preferentially occupies the Te chains that carry the CDW, where it changes the calculated interatomic distances of its chain by about \SI{0.2}{\angstrom}; the modulation nevertheless retains its period, its gap signatures and its phase correlation over several periods. The softening scale of the amplitude mode, which tracks the ordering temperature of the CDW, is lowered by only about one tenth, and the damping of the mode and the broadening of the CDW-coupled phonons share an energy scale comparable to the thermal energy at the ordering temperature. Macroscopic shielding thus reaches the temperature range of the filamentary transition while the CDW retains its spatial correlations and its collective dynamics, which points to improved coupling of superconducting filaments like those of the parent rather than to a return of gapped states to the Fermi level. Dilute substitution on the sublattice hosting a competing order can therefore strengthen superconductivity while suppressing that order only marginally.

\section{Results and Discussion}

\subsection{Dilute Se substitution produces shielding well above the bulk transition temperature of the parent}\label{sec:squid}

\begin{figure}[!htbp]
\centering
\includegraphics[width=\linewidth]{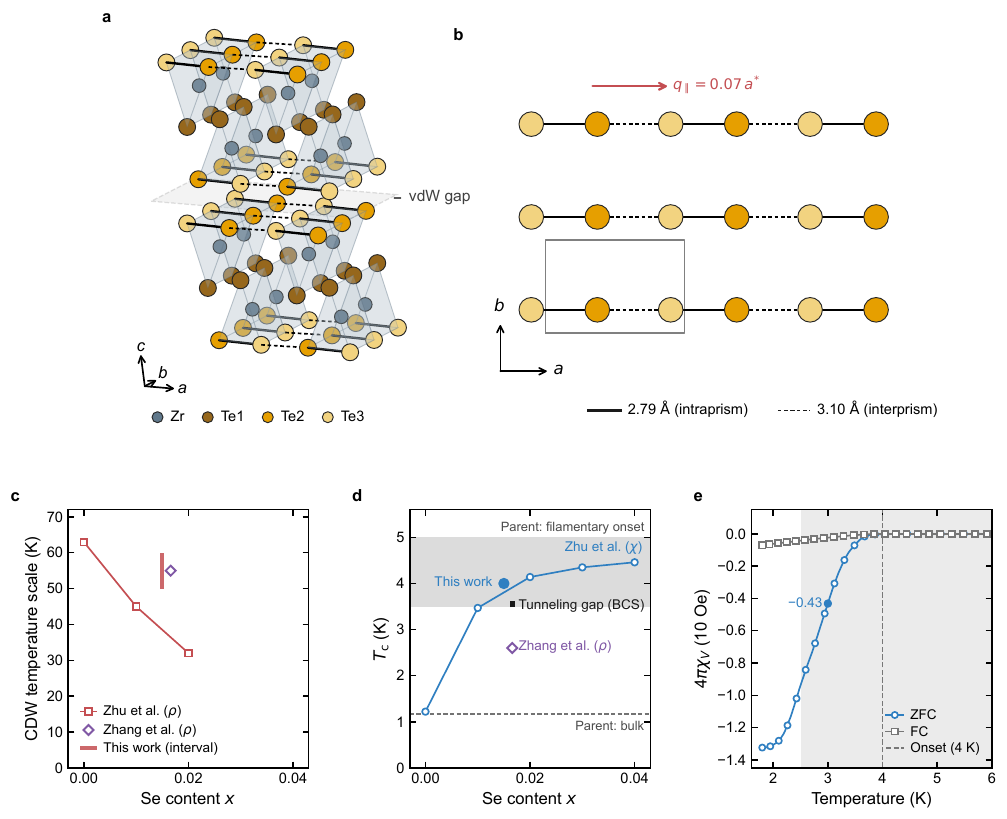}
\caption{\label{fig:structure} Structure and superconducting response of ZrTe$_{2.985}$Se$_{0.015}$. a) Two layers of the monoclinic structure (space group $P2_1/m$, $\beta=\ang{97.8}$; experimental atomic coordinates of ref.~\cite{Geremew2018}) in orthographic projection, with ZrTe$_6$ trigonal prisms (Zr-Te distances below \SI{3.0}{\angstrom}), Te2-Te3 distances along $a$ (solid: \SI{2.79}{\angstrom}, intraprism; dashed: \SI{3.10}{\angstrom}, interprism) and the van der Waals gap at which the crystal cleaves. b) Te2-Te3 chains of the cleavage surface projected on the $ab$ plane, with the unit cell (gray) and the in-plane component of the CDW wave vector. c) CDW temperature scales versus Se content: resistive anomaly of the series of Zhu et al.\ \cite{Zhu2016} (line: guide to the eye) and resistive anomaly of an independent crystal of nominal composition $x=0.015$ \cite{Zhang2025}; vertical bar: CDW-related interval identified in this work, bounded by the measured temperatures; it is not the uncertainty of a transition temperature. d) Superconducting transition temperatures versus Se content: susceptibility of the Zhu et al.\ series and resistive transition of Zhang et al.; for this work, the diamagnetic onset of the crystal used for magnetization (filled circle) and the weak-coupling BCS temperature of the tunneling gap, measured on another crystal of the same composition (bar). The points of Zhang et al.\ and of the tunneling gap are offset horizontally for clarity. Gray band: onset of the resistive, filamentary transition in pristine crystals \cite{Yamaya2012,Tsuchiya2017,Nomura2021}; dashed line: bulk transition of pristine ZrTe$_3$ from the specific heat \cite{Yamaya2012}. The temperatures shown were obtained with different probes; the Se contents of the Zhu series \cite{Zhu2016} and of this work are measured values, whereas that of ref.~\cite{Zhang2025} is nominal. e) Zero-field-cooled (ZFC) and field-cooled (FC) volume susceptibility in an in-plane field of \SI{10}{Oe}, without demagnetization correction; dashed: onset near \SI{4}{K}, where $4\pi\chi_V=-8\times10^{-4}$ is too small to be seen on this scale; gray band: temperatures at which none of the pristine single crystals of ref.~\cite{Nomura2021} shows diamagnetism; the value at \SI{3.0}{K} is marked.}
\end{figure}

A Se content of $x=0.015$ corresponds to one Se per 200 Te atoms, or one per 133 chain atoms if Se occupies only Te2 and Te3. In the substitution series, this composition lies in the range in which superconductivity is already enhanced while the resistive CDW anomaly persists (Figure~\ref{fig:structure}c,d) \cite{Zhu2016,Zhang2025}, so that both orders can be examined while they are coherent. We measured magnetization and time-resolved reflectivity on the same crystal, and STM and Raman spectra on other crystals of the same composition, which the supplier confirmed by X-ray fluorescence after growth (Experimental Section).

The zero-field-cooled susceptibility in an in-plane field of \SI{10}{Oe} becomes diamagnetic between 4.6 and \SI{4.0}{K} (Figure~\ref{fig:structure}e): its magnitude is below $10^{-4}$ at \SI{4.6}{K}, and $4\pi\chi_V=-8\times10^{-4}$ at \SI{4.0}{K}. We adopt this diamagnetic onset near \SI{4}{K} as our operational definition of the superconducting transition temperature, $T_{\mathrm{c}}\approx\SI{4}{K}$. Below the onset, the shielding increases continuously: before demagnetization correction, $4\pi\chi_V$ (Gaussian units) is $-0.43$ at \SI{3.0}{K}, $-1.23$ at \SI{2.2}{K} and $-1.32$ at \SI{1.8}{K}, the lowest temperature measured, at which it has not yet saturated. These values indicate shielding comparable to perfect diamagnetism. Because connected superconducting regions can screen a nonsuperconducting interior and the demagnetization factor was not measured independently, determining the superconducting volume fraction itself requires a thermodynamic measurement. The field-cooled susceptibility at \SI{1.8}{K} is 0.053 times the zero-field-cooled value, and the magnetization loop is hysteretic, which indicates strong irreversibility (Supporting Information).

The onset is more than three times the bulk transition temperature of the parent, \SI{1.17}{K} from the specific heat \cite{Yamaya2012} and \SI{1.22}{K} from the susceptibility \cite{Zhu2016} (Figure~\ref{fig:structure}d). It is close to the \SI{3.8}{K} interpolated to $x=0.015$ from the series of Zhu et al.\ \cite{Zhu2016} and lies above the resistive transition, \SI{2.6}{K}, of an independent crystal of nominal composition $x=0.015$ \cite{Zhang2025}. The Se contents of the Zhu series were measured by energy-dispersive X-ray spectroscopy and are lower than the starting compositions \cite{Zhu2016}; that of our crystals was confirmed by X-ray fluorescence, so that both composition scales refer to measured contents.

This shielding appears at temperatures at which pristine crystals superconduct only in filaments. In pristine ZrTe$_3$, a resistive transition begins at 3.5 to \SI{5}{K} \cite{Yamaya2012,Tsuchiya2017,Nomura2021}, but this superconductivity is filamentary: in four pristine crystals grown at different temperatures, the resistance decreases steeply along both in-plane axes near \SI{3.5}{K}, yet none of the crystals is diamagnetic above \SI{2.5}{K}, and two show no resolved diamagnetic transition down to \SI{1.8}{K} \cite{Nomura2021} (gray band in Figure~\ref{fig:structure}e). In polycrystalline ZrTe$_3$, in which the superconductivity is filamentary with a resistive onset of \SI{5.2}{K}, diamagnetism appears at \SI{3.8}{K} but corresponds to a superconducting volume fraction of only about 0.06 \cite{Yadav2012}. In the substituted crystal, $4\pi\chi_V$ is already $-0.43$ at \SI{3.0}{K}. Shielding of this magnitude requires supercurrents that exclude the field from a large part of the specimen volume, and hence a superconducting phase that is coherent over distances much larger than the penetration depth. One substituent per 200 Te atoms therefore produces macroscopic shielding at temperatures at which pristine single crystals show none, even where their resistive transition has already begun. Because the diamagnetic onset lies within the temperature range of the filamentary transition of the parent, the substitution appears to extend across the crystal a superconductivity that pristine crystals show only in filaments, rather than to create one with a higher transition temperature. In the phase diagram of the Se series, this enhancement accompanies the suppression of the long-range CDW order \cite{Zhu2016}; the following sections establish how the CDW responds at this composition.

\subsection{The charge-density wave retains the period of the parent and a gap well above the mean-field value}\label{sec:stm}

\begin{figure}[!htbp]
\centering
\includegraphics[width=\linewidth]{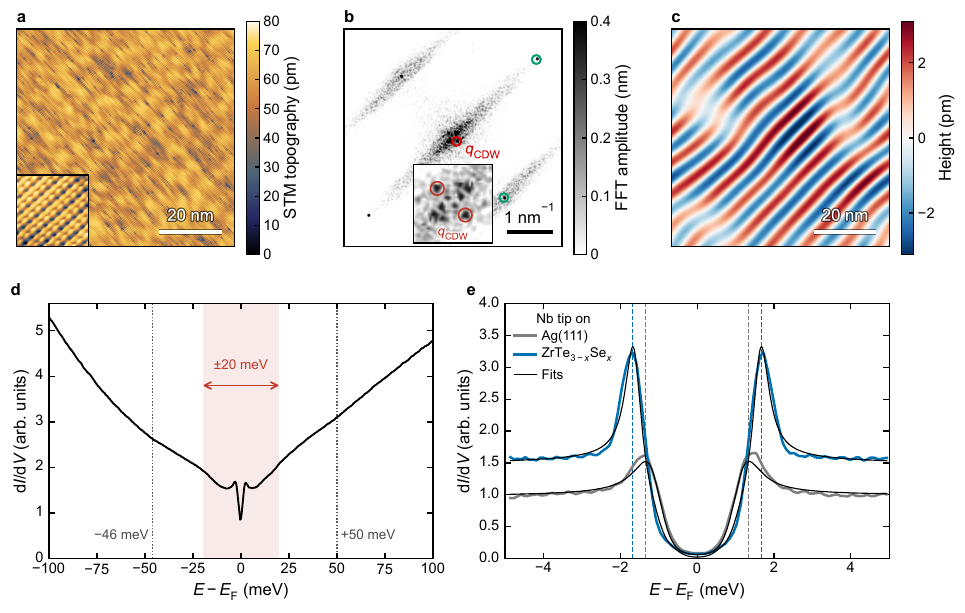}
\caption{\label{fig:stm} Charge modulation and tunneling spectra at the same composition. a) STM topograph of the cleaved ZrTe$_{3-x}$Se$_x$ surface (setpoint parameters: \SI{50}{mV} and \SI{20}{pA}). Inset: Atomic-resolution image. b) Fast Fourier transform (FFT) of panel a (spatial frequency in cycles per nm). Inset: Zoom into the central part of the FFT. Green circles mark the atomic lattice peaks and red circles mark the CDW peaks $\pm q_\mathrm{CDW}$. c) CDW component of (a) obtained with Gaussian Fourier filters of width \SI{0.025}{nm^{-1}} around $\pm q_\mathrm{CDW}$; apparent stripe terminations are not identified as CDW dislocations. d) Tunneling spectrum of ZrTe$_{3-x}$Se$_x$ taken with a normal-metal tip.
A CDW related partial suppression of the conductance is evident within $\pm$\SI{20}{meV} (shaded area) and kinks near $-46$ and $+$\SI{50}{meV} (dotted lines) are evident. The narrow feature near zero bias is not assigned to the CDW but stems from the superconducting pairing gap. e) Tunneling spectra taken at $\sim1.4\rm\,K$ with a superconducting Nb tip on Ag(111) and on the ZrTe$_{3-x}$Se$_x$ sample (scaled $\times 1.5$ for clarity), with respective fits minimizing $\chi^2$ (black lines); dashed lines mark the coherence peaks at $\pm$\SI{1.34}{meV} and $\pm$\SI{1.67}{meV}.}
\end{figure}

The charge modulation itself is still present at this composition. Large scale STM topographs on a cleaved surface reveal unidirectional stripe patterns with a period of about \SI{8.1}{nm}, obtained from the Fourier transform and equal to the parent compound CDW period $14a\approx\SI{8.26}{nm}$ within the image resolution (Figure~\ref{fig:stm}a,b). The Fourier filtered CDW component shows apparent distortions and suppressions of the stripes (Figure~\ref{fig:stm}c). However, because Fourier filtering of a finite image can itself produce such features, we do not identify them as CDW dislocations. Along the chains, the Fourier peak of the CDW is nearly as narrow as the image size allows (Supporting Information), and the phase of the modulation remains correlated over at least four to six CDW periods, 35 to \SI{50}{nm}; across the chains, the correlation length differs between fields of view. The modulation amplitude is below half of its mean in at most about one tenth of the imaged area in large scans (Supporting Information).

Tunneling spectroscopy shows signatures of both, CDW and superconducting, orders. The conductance is partially suppressed within about $\pm\SI{20}{meV}$ around the Fermi energy $E_\mathrm{F}$ and shows kinks near $-46$ and $+\SI{50}{meV}$ (Figure~\ref{fig:stm}d). These energies lie within the range of reported CDW gaps, 19 to \SI{51}{meV}, observed in photoemission experiments on quasi-one-dimensional sheets of this composition away from the gapless $\bar{\mathrm{B}}$ point \cite{Zhang2025}. For the photoemission gap energies $\Delta_{\mathrm{CDW}}$ and the CDW temperature of this composition, \SI{55}{K} \cite{Zhang2025}, $2\Delta_{\mathrm{CDW}}/k_{\mathrm{B}}T_{\mathrm{CDW}}$ is 8 to 22, whereas weak-coupling mean-field theory gives 3.5. The CDW gap thus corresponds to a mean-field equivalent, $2\Delta_{\mathrm{CDW}}/3.5k_{\mathrm{B}}$, of about 120 to \SI{340}{K}. A ratio of 8 to 22 is consistent with the separation of local CDW formation from long-range ordering expected in quasi-one-dimensional systems \cite{LeeRiceAnderson1973}, with the pseudogap observed in photoemission on quasi-one-dimensional sheets of the parent compound above its CDW temperature \cite{Yokoya2005}, and with the phonon narrowing that begins between 100 and \SI{130}{K} (Section~\ref{sec:raman}); strong coupling and the anisotropy of the gap can also contribute to this ratio. On the meV scale, a superconducting Nb tip resolves superconducting coherence peaks at $\pm\SI{1.67}{meV}$ on the sample and at $\pm\SI{1.34}{mV}$ in a reference measurement on a normal-conducting Ag(111) sample (Figure~\ref{fig:stm}e). Fits of both spectra (Figure~\ref{fig:stm}e; fit details in the Supporting Information) yield a tip gap of $\Delta_\mathrm{t}=1.09$ to \SI{1.11}{meV} and a sample gap of $\Delta_\mathrm{s}=0.53$ to \SI{0.55}{meV}; the ranges reflect a one standard error fit uncertainty, resulting mainly from experimental noise, and are not a measurement statistics confidence intervals. The sample gap corresponds to a weak-coupling BCS temperature of 3.7 to \SI{3.9}{K}, about 0.3 to \SI{0.1}{K} below the diamagnetic onset. It has the size expected for pairing that begins near the onset and shows that the surface of the substituted crystal itself is also superconducting; because $T_{\mathrm{c}}$ and $\Delta$ were obtained from magnetization measurements and tunneling spectroscopy on different crystals, respectively, we do not infer the BCS coupling strength from their ratio.

Both orders are therefore present at this composition, and the mean-field equivalent of the CDW gap exceeds the ordering temperature by a factor of 2 to 6. The ability of the substituent to pin the phase of the CDW depends on how strongly it perturbs the electrons that carry the modulation, and hence on the site that it occupies.

\subsection{Se preferentially occupies the chains that carry the charge-density wave}\label{sec:dft}

\begin{figure}[!htbp]
\centering
\includegraphics[width=\linewidth]{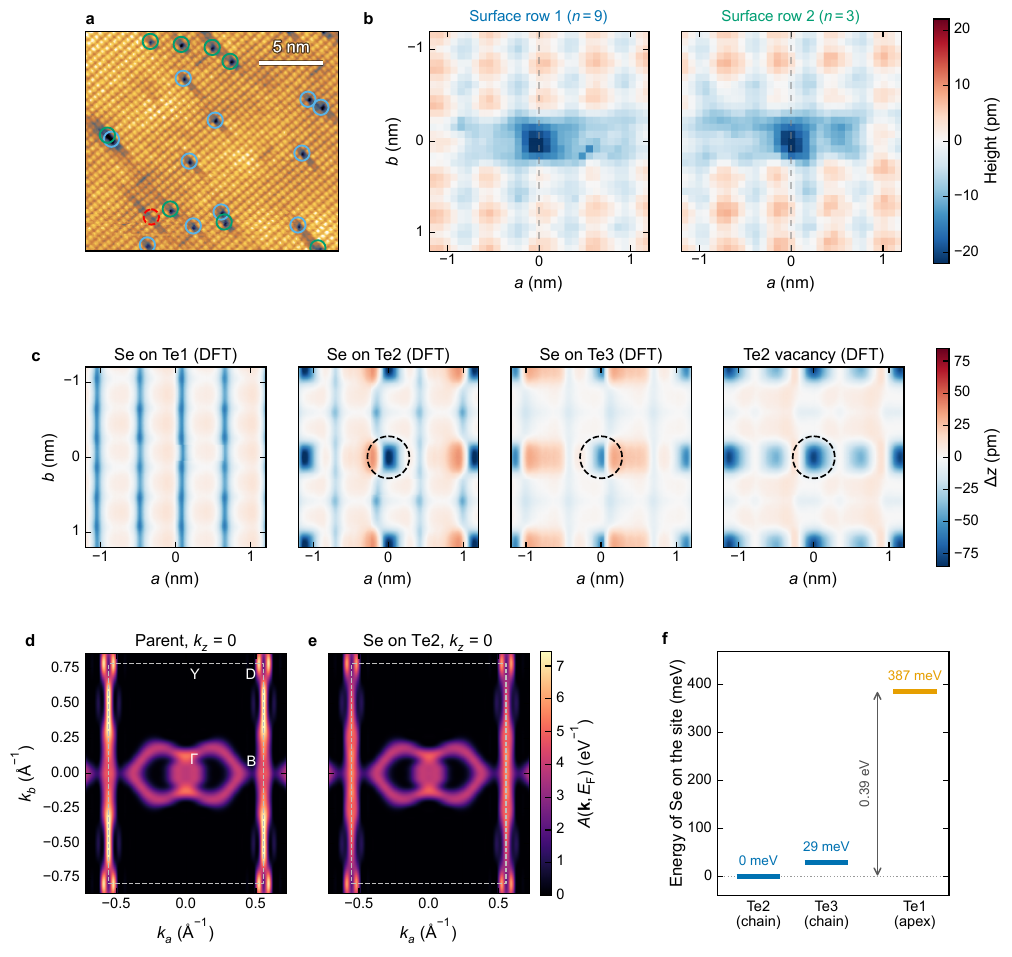}
\caption{\label{fig:dft} Chain-site defects, calculated substitution contrast, unfolded electronic structure and site energies. a) STM topograph recorded at \SI{+500}{mV} and \SI{10}{pA}; circles mark the dark defects on the two surface Te rows (blue: surface row 1, green: surface row 2, dashed red: a subsurface defect not assigned to either Te2 or Te3). b) Average of the defects in (a) away from the image boundary, 9 on surface row 1 and 3 on surface row 2, shown as apparent height relative to the surroundings ($2.4\times\SI{2.4}{nm^2}$, $a$ horizontal). The defects are distinguished by their relative position (vertical dashed line) with respect to the atomic rows. c) Change of the simulated apparent height $\Delta z$ caused by Se on Te1, Te2 and Te3 and by a Te2 vacancy (periodic $2\times3\times1$ cells, $x=1/12$, Tersoff-Hamann approximation, \SI{+500}{mV}); dashed circles mark the defect, whose periodic copies also appear in the maps; the vacancy also depresses the neighboring Te2 sites. Measured and simulated maps have different color scales and are not compared quantitatively. d) Unfolded parent spectral function at the Fermi level ($k_z=0$, Gaussian broadening \SI{100}{meV}; dashed: first Brillouin zone; point labels as in ref.~\cite{Zhang2025}). e) The same for Se on Te2, on the same color scale; the maps show broadened near-Fermi-level spectral weight and do not resolve the CDW gap. Difference maps and the regional changes of all defect cells are given in the Supporting Information. f) Calculated energy of Se on the three Te sites relative to Te2 (periodic $2\times3\times1$ cells); the chain sites lie 0.36 to \SI{0.39}{eV} below the apex site.}
\end{figure}

Atomic-scale topographs show dark defects centered on the surface Te rows, which consist of the chain atoms Te2 and Te3 (Figure~\ref{fig:dft}a,b). Their density, 0.0055 to 0.0069 per surface Te atom, evaluated in three fields of view across the sample surface, is close to the 0.0075 expected if the Se occupies only the chain sites. The count alone does not determine the composition, because native Te vacancies produce similar contrast, the detection efficiency is unknown and pure ZrTe$_3$ crystals were not imaged for comparison.

First-principles calculations identify the preferred Se substitution site. In periodic $2\times3\times1$ supercells, the energy is lowest for Se on Te2, \SI{29}{meV} higher for Se on Te3 and \SI{387}{meV} higher for Se on the apex site Te1 (Figure~\ref{fig:dft}f); the apex cell was calculated with a different $k$ mesh from the chain cells (Experimental Section), and the resulting uncertainty of the \SI{387}{meV} difference was not quantified. The two chain sites are thus nearly equivalent for Se, whereas the apex site is disfavored by about four times the thermal energy at the growth temperatures used for ZrTe$_3$ crystals, 1010 to \SI{1130}{K} \cite{Nomura2021}. If Se were distributed in thermal equilibrium at these temperatures, with equal site multiplicities and without entropic contributions, about one Se atom in a hundred would occupy an apex site. Simulated constant-current images of Se on either chain site reproduce a localized depression, whereas Se on Te1 produces a different contrast (Figure~\ref{fig:dft}c). A Te2 vacancy also lowers the apparent height, and the calculated depths, 52 to \SI{88}{pm}, exceed the measured 15 to \SI{25}{pm}, so that we compare the contrasts qualitatively. Density, contrast and site energies thus indicate that Se preferentially occupies the chains that carry the CDW. The location of the chemical perturbation does not depend on the chemical identity of the individual defects: Te vacancies, to which superconductivity between 3 and \SI{3.6}{K} has been ascribed in Te-deficient ZrTe$_3$ \cite{Wang2023,Manna2026}, may account for some of the defects and part of the superconducting response, but a vacancy on a surface Te row perturbs the same sublattice.

On the chain sites, the substituent distorts the bonding of its own chain. In the defect cells, Se lies 2.61 and \SI{3.09}{\angstrom} from its two Te neighbors, whereas the chains of the calculated pristine cell alternate between Te-Te distances of 2.82 and \SI{2.92}{\angstrom}; the calculated difference between the long and the short distance thus increases from 0.10 to \SI{0.48}{\angstrom}. Relative to the calculated pristine cell and to the experimental structure (2.79 and \SI{3.10}{\angstrom}, Figure~\ref{fig:structure}a) alike, Se shortens one interatomic distance of its chain by about \SI{0.2}{\angstrom}, as expected for the smaller Se atom. Chains without Se in the same defect cells, which were relaxed with a smaller Hubbard $U$ than the pristine cell (Experimental Section), retain Te-Te distances of 2.81 to \SI{2.92}{\angstrom}, within \SI{0.01}{\angstrom} of the pristine values, so the difference in $U$ does not account for the changes on the substituted chain (Supporting Information). The periodic images of the defect lie only \SI{1.15}{nm} apart along $a$, so the calculations describe a dense defect array and do not establish the spatial extent of the distortion around an isolated substituent.

The electronic states that form the CDW are perturbed as well, but the geometry of their Fermi surface is not. The unfolded spectral function at the Fermi level shows a central pocket elongated along $a^*$ and quasi-one-dimensional sheets near the zone boundary (Figure~\ref{fig:dft}d), as observed by photoemission \cite{Zhang2025}. Se on Te2 or Te3 preserves the geometry of the sheets (Figure~\ref{fig:dft}e) but lowers their broadened Fermi-level spectral weight by a fraction of 0.08 to 0.13 and that of the central region by 0.05 to 0.08; Se on Te1 lowers the sheet weight but raises the central weight, and a Te2 vacancy lowers both by larger fractions (Supporting Information). Chain-site substitution thus preserves the quasi-one-dimensional sheets. The comparison is made for cells with 5.6 times the Se content of the crystals, in one $k_z$ plane and with a broadening of 100 to \SI{200}{meV}, larger than the CDW gap energies; it therefore examines the geometry of the sheets, not the gap, the scattering rates or the density of states available for pairing.

The defect density also determines the length scales on which the substituent perturbs the two orders. The areal spacing of the defects is 4.2 to \SI{4.3}{nm}, about half the CDW period, whereas along a single chain Se occurs only once every \SI{40}{nm}, or every five CDW periods, if all Se occupies the chains. A one-band orbital estimate from the field dependence of the shielding gives an indicative coherence length of about \SI{17}{nm}, four times the areal spacing (Supporting Information). Because the field is applied in the plane, this length is the geometric mean of an in-plane and the out-of-plane coherence length; in the Se series the upper critical field is smallest for fields along $c$ \cite{Zhu2016}, so the in-plane coherence lengths are longer than this mean. The estimated coherence length is therefore compatible with averaging over several defects, whereas the substitution remains sparse along an individual chain.

STM topographs directly show how the CDW responds to these defects: The $70\times\SI{70}{nm^2}$ field of view in Fig.~\ref{fig:stm}a contains more than 200 defects.
However, the extracted CDW modulation (Fig.~\ref{fig:stm}c) shows only a relatively weak correlation of $\sim0.05$ with the defect positions (Supporting Information).
Individual defects neither clearly select a phase of the CDW nor significantly affect its amplitude at their positions. The persistence of phase correlations over several CDW periods, together with the absence of a strong phase preference at the defects, is consistent with weak collective pinning \cite{FukuyamaLee1978,LeeRice1979}.

The substituent thus preferentially occupies the chains that carry the CDW and to which the filamentary superconductivity of the parent has been ascribed \cite{Yamaya2012,Tsuchiya2017,Nomura2021}, and distorts them at the atomic scale once every five CDW periods along a chain. The CDW nevertheless shows no resolved local response: although the calculated difference between the long and the short distance increases from 0.10 to \SI{0.48}{\angstrom} at the substituent, the modulation is not measurably suppressed at the defects at a resolution of about \SI{5}{nm}, and its phase shows no strong preference there.

\subsection{Phonons coupled to the CDW retain the signature of its gap}\label{sec:raman}

\begin{figure}[!htbp]
\centering
\includegraphics[width=\linewidth]{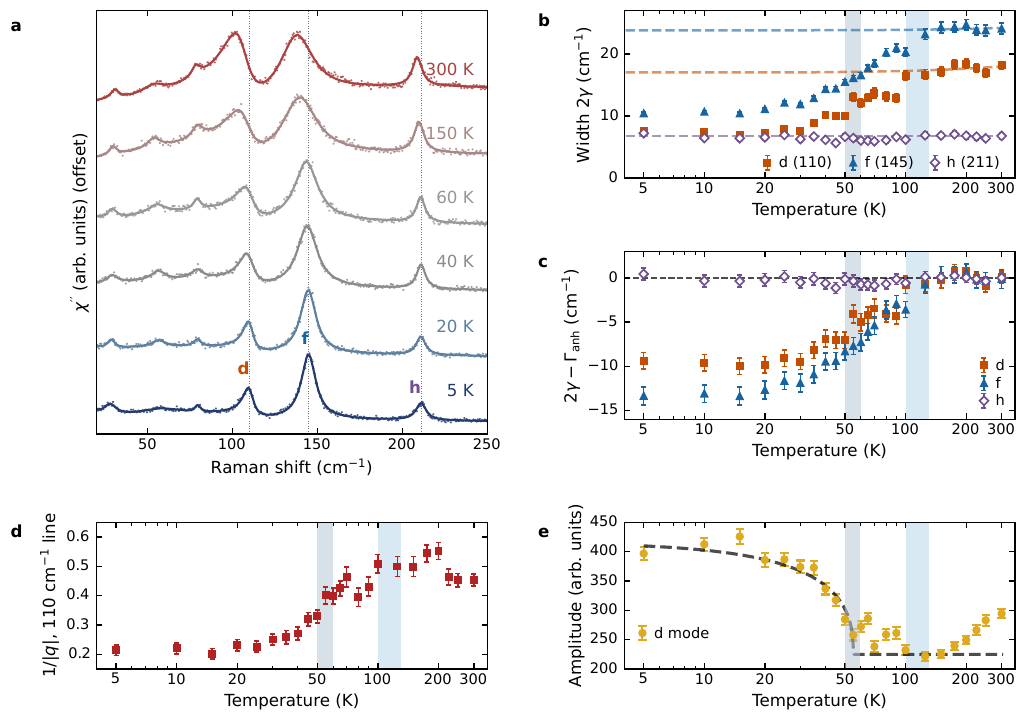}
\caption{\label{fig:raman} Mode-selective phonon damping. a) Individually scaled and offset Bose-corrected Raman response at selected temperatures (symbols) with fits (lines); dotted lines mark the modes near 110, 145 and \SI{211}{cm^{-1}}, candidate counterparts of the parent modes d, f and h of ref.~\cite{Hu2015}. b) Width parameters $2\gamma$ (Lorentzian full width; Fano width parameter for the \SI{110}{cm^{-1}} line) with phenomenological anharmonic references fitted above \SI{125}{K} (dashed). c) Width parameters minus their anharmonic references, $2\gamma-\Gamma_{\mathrm{anh}}$; error bars combine fit errors with the propagated uncertainty of the reference. d) Inverse Fano parameter of the line near \SI{110}{cm^{-1}}. e) Peak height of mode d; dashed line: order-parameter-like curve with an onset near \SI{55}{K}. Shading in b to e: 50 to \SI{60}{K} (gray) and 100 to \SI{130}{K} (blue). Unless stated otherwise, error bars are statistical fit errors; the dependence of the \SI{110}{cm^{-1}} width on the line shape (change when the Fano profile is replaced by a Lorentzian, up to \SI{5.1}{cm^{-1}}) is given in the Supporting Information.}
\end{figure}

The linewidths of phonons coupled to the electronic states involved in CDW formation are sensitive to the electronic gap. In pristine ZrTe$_3$, certain $A_g$ modes exhibit pronounced linewidth anomalies, reflecting their momentum-dependent coupling to the electronic states associated with the CDW \cite{Hu2015,Gleason2015}. In our measured Raman spectra, six phonon modes are resolved. Based on their frequencies and temperature dependence, the modes near 110, 145, and \SI{211}{cm^{-1}} are candidate counterparts of the modes labeled d, f, and h in pristine ZrTe$_3$ by Hu et al.\ \cite{Hu2015}, respectively (Figure~\ref{fig:raman}a). However, establishing these assignments would require polarization selection rules or calculated phonon eigenvectors. In the parent compound, modes d and f narrow upon approaching the CDW transition, whereas mode h exhibits no comparable linewidth anomaly \cite{Hu2015}. Additional lines near 115 and \SI{152}{cm^{-1}}, which emerge below the CDW transition in pristine ZrTe$_3$ \cite{Zhu2016}, are not resolved as separate features in our spectra. Their proximity to the candidate d and f modes (within approximately 5 and \SI{7}{cm^{-1}}, respectively), together with the linewidths of these modes at low temperatures, may prevent their resolution.

In the substituted crystal, modes d and f are broader than the other modes, as in the parent compound. The larger widths indicate stronger coupling of these modes to the electronic continuum. The mean linewidths of d and f decrease from 17.6 and \SI{24.0}{cm^{-1}} in the 125 to \SI{300}{K} range to 7.3 and \SI{10.7}{cm^{-1}} in the 5 to \SI{20}{K} range, corresponding to reductions by factors of 2.4 and 2.2, respectively. In contrast, the linewidth of h remains nearly unchanged (Figure~\ref{fig:raman}b). Relative to an anharmonic reference fitted above \SI{125}{K} \cite{Klemens1966,Balkanski1983,AbdulAziz2024}, the linewidths of d and f lie below the expected values by about 10 and \SI{13}{cm^{-1}}, respectively, at low temperature, whereas h follows its anharmonic reference throughout (Figure~\ref{fig:raman}c). This anomalous, mode-selective narrowing follows that of the parent compound, where these phonons couple to the chain-derived electronic states and lose decay channels as the partial CDW gap opens. The inverse Fano parameter, $1/|q|$, of mode d decreases in parallel, from about 0.45 to 0.21 on cooling (Figure~\ref{fig:raman}d). The narrowing persists when mode d is fitted with a Lorentzian instead of a Fano profile (Supporting Information).

The linewidths of modes d and f begin to deviate from their anharmonic references between 130 and \SI{100}{K} (Figure~\ref{fig:raman}c). This onset lies well above the CDW-related interval of 50 to \SI{60}{K} (Section~\ref{sec:trr}) and is consistent with the mean-field equivalent of the CDW gap (Section~\ref{sec:stm}), as well as with the Raman signatures observed below about \SI{100}{K} in Se-substituted crystals without long-range CDW order \cite{Zhu2016}. Between 50 and \SI{55}{K}, the linewidth of mode d increases by $3.0\pm0.9$~\si{cm^{-1}} (Figure~\ref{fig:raman}b). This increase persists for other line shapes and other starting values of the fit (Supporting Information). With \SI{5}{K} between successive spectra, it is either a discontinuous change or a crossover within \SI{5}{K}.

The fitted peak height of mode d decreases by about one quarter on cooling from 300 to \SI{135}{K} and increases at lower temperatures, steeply below about \SI{55}{K}, to nearly twice its \SI{135}{K} value (Figure~\ref{fig:raman}e). The steep increase resembles the temperature dependence of the CDW order parameter, with an onset about \SI{8}{K} below the CDW transition of the parent compound.

Because d and f couple to the chain-derived electronic states on the Fermi surface, as in the parent compound \cite{Hu2015}, they are sensitive to the local CDW gap. This mode-selective sensitivity, already observed in the parent compound, extends to temperatures well above the onset of long-range CDW order. The collective excitation of the CDW, its amplitude mode, shows how the long-range order itself develops.

\subsection{The softening of the amplitude mode follows the lowered CDW temperature}\label{sec:trr}

\begin{figure}[!htbp]
\centering
\includegraphics[width=\linewidth]{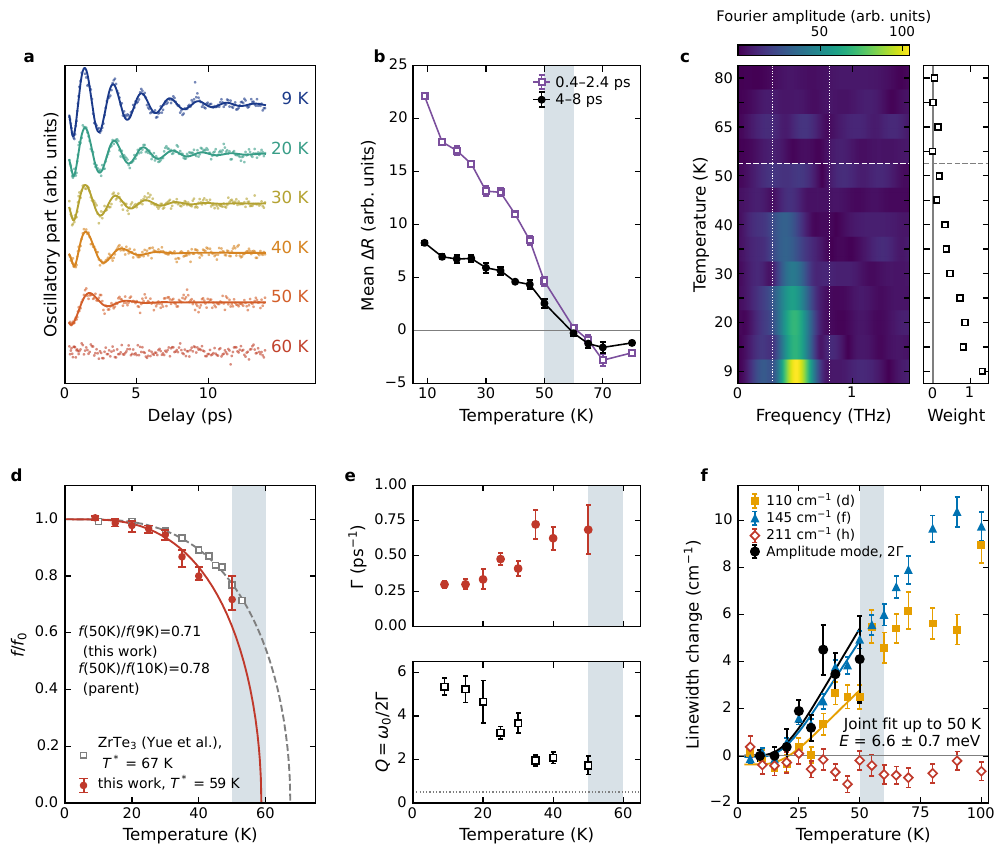}
\caption{\label{fig:pp} CDW amplitude mode of the superconducting crystal, its thermal damping and the common broadening of the CDW-coupled phonons (pump power \SI{0.4}{mW}; reflectivity in arbitrary units). a) Oscillatory part after subtraction of the fitted non-oscillatory response (Supporting Information), offset on a common scale, with damped-cosine fits up to \SI{50}{K}. b) Mean measured reflectivity change in the delay ranges 0.4 to \SI{2.4}{ps} and 4 to \SI{8}{ps}; error bars follow from the noise before time zero (extended analysis in the Supporting Information). c) Fourier amplitude of the residual after subtraction of a non-oscillatory background (0.6 to \SI{8}{ps}; Supporting Information), one row per scan (dotted lines: integration band), and the Fourier weight integrated from 0.3 to \SI{0.8}{THz} above the noise floor, normalized to its mean at 9 to \SI{20}{K} (right); dashed line: boundary between the scans at 50 and \SI{60}{K}. d) Fitted frequency normalized to the zero-temperature value $f_0$ of the mean-field fit $f_0\tanh[1.74(T^*/T-1)^{1/2}]$ (lines), compared with pristine ZrTe$_3$ \cite{Yue2023} (open squares, obtained with different excitation and probe conditions); $f_0=0.501$ and \SI{0.467}{THz} for this crystal and the parent; the directly measured softening ratios, $f(\SI{50}{K})/f(\SI{9}{K})=0.77$ for this crystal and $f(\SI{50}{K})/f(\SI{10}{K})=0.78$ for the parent, are given in the panel; \SI{45}{K} omitted (Supporting Information). e) Damping rate $\Gamma=1/\tau_{\mathrm d}$ (top) and quality factor $Q=\omega_0/2\Gamma$ with $\omega_0^2=(2\pi f)^2+\Gamma^2$ (bottom; errors propagated without covariance; dotted line: critical damping, $Q=0.5$). f) Change of the widths on warming: damping-equivalent width $2\Gamma$ of the amplitude mode relative to \SI{9}{K} (\SI{45}{K} excluded) and Raman width parameters of d, f and h relative to their mean at 5 and \SI{10}{K}; lines: joint fit of $w_0+A\exp(-E/k_{\mathrm{B}} T)$ to the amplitude mode, d and f up to \SI{50}{K} with a common activation energy $E=6.6\pm0.7$~\si{meV}; mode h shows no activated term. The fits of the reflectivity transients describe the long-lived signal as a step at time zero. Error bars in (d) and (e) are moving-block residual-bootstrap intervals with a coverage of 0.68 (Supporting Information). Gray shading in b, d, e and f: interval in which the mode becomes unresolved.}
\end{figure}

Time-resolved reflectivity measured on the crystal used for magnetization reveals a coherent oscillation near \SI{0.50}{THz} (Figure~\ref{fig:pp}a,c), which we assign to the CDW amplitude mode observed in pristine ZrTe$_3$ near \SI{0.47}{THz} in time-resolved reflectivity and near \SI{18}{cm^{-1}} (\SI{0.54}{THz}) in Raman scattering \cite{Yue2023,Hu2015}. Its low-temperature frequency thus lies between the values reported for the parent with the two techniques. Because the amplitude-mode frequency scales with the square root of the dimensionless electron-phonon coupling constant \cite{LeeRiceAnderson1974}, its low-temperature value is relatively insensitive to changes in the coupling strength. The temperature dependence of the mode, which probes the dynamics of the CDW order parameter \cite{Sayers2020,Sayers2025}, is the more sensitive measure. The mode lies below the spectral range of our Raman measurements and is resolved in the reflectivity transients from the base temperature of \SI{3}{K} up to \SI{50}{K}.

On warming from 9 to \SI{50}{K}, the mode softens from 0.504 to \SI{0.390}{THz}, a ratio of $0.77\pm0.06$, while its damping rate $\Gamma$ increases from 0.30 to \SI{0.68}{ps^{-1}} and its quality factor $Q$ decreases from 5.4 to 1.9; the mode remains underdamped throughout (Figure~\ref{fig:pp}d,e; the oscillator parameters at \SI{45}{K} are not determined by the fit; Supporting Information). At \SI{50}{K}, the highest temperature at which the mode is resolved, this ratio agrees within its uncertainty with that of pristine ZrTe$_3$, whose amplitude-mode frequency decreases to 0.78 times its value at \SI{10}{K} on warming to \SI{50}{K} \cite{Yue2023}. At 35 and \SI{40}{K}, by contrast, the normalized frequency lies below that of the parent by more than its uncertainty (Figure~\ref{fig:pp}d). We quantify this shift by fitting both data sets with the mean-field form $f_0\tanh[1.74(T^*/T-1)^{1/2}]$, which gives comparative softening scales $T^*$ of $59\pm2$~\si{K} for this crystal and \SI{67}{K} for the parent, whose data were obtained with a different setup and a higher incident fluence. The fitted values of $T^*$ are model-dependent characteristic scales rather than independently determined thermodynamic transition temperatures. Their ratio, $0.88\pm0.03$, or 0.91 if the frequency follows the square root of the mean-field gap (Supporting Information), is close to that of the resistive CDW temperatures at this composition and in the parent, 0.87 for 55 and \SI{63}{K} \cite{Zhang2025,Zhu2016}. The softening scale of the mode thus tracks the ordering temperature of the CDW, which is lowered by about one tenth at this composition, rather than the mean-field equivalent of its gap, 120 to \SI{340}{K}. The substitution lowers the softening scale without a resolved change of the frequency at temperatures well below the ordering temperature.

Three changes define a CDW-related interval of 50 to \SI{60}{K}. Between these temperatures, the oscillatory weight obtained from a Fourier analysis without an oscillator model reaches the noise level, and adding an oscillation no longer lowers the Bayesian information criterion of the fit (Figure~\ref{fig:pp}c); the reflectivity change at delays of 0.4 to \SI{8}{ps} decreases to zero and is negative at \SI{65}{K} and above (Figure~\ref{fig:pp}b); and the Raman linewidth of d increases between 50 and \SI{55}{K} (Section~\ref{sec:raman}). The interval agrees with the resistive anomaly near \SI{55}{K} in a crystal of nominal composition $x=0.015$ \cite{Zhang2025} and is close to the \SI{56}{K} below which diffraction finds long-range order in the parent, a scale distinct from its \SI{63}{K} transition \cite{Yue2020}. Establishing a thermodynamic transition would require temperature-dependent diffraction. We base the interval on the three changes together because the visibility of the mode alone is limited by its damping and its decreasing amplitude \cite{Sayers2025}: in tests with synthetic oscillations, lowering the frequency from its \SI{9}{K} to its \SI{50}{K} value reduces the recovered weight only to 0.87, whereas the change of damping alone reduces it to 0.35, and an oscillation whose damping continued the measured trend would not be resolved above \SI{60}{K} (Supporting Information).

Within the measured range, the frequency does not depend on the excitation density: at \SI{9}{K}, it remains between 0.490 and \SI{0.502}{THz} over a sevenfold range of pump power without a systematic trend, while the oscillation amplitude increases fourfold; at \SI{3}{K}, the frequency varies by at most a fraction of 0.04 over a 3.5-fold range of pump power (Supporting Information). Between 3 and \SI{9}{K}, the frequency shows no anomaly at the onset of superconductivity (Supporting Information). From the absorbed pump energy and the heat capacity, the excited volume is estimated to heat above $T_{\mathrm{c}}$ after each pulse (Supporting Information), so that these measurements characterize the photoexcited state; testing the equilibrium coupling between the two orders calls for excitation that leaves the condensate intact. The superconducting crystal thus hosts a collective CDW mode that can be excited and detected optically.

\subsection{The amplitude mode and the CDW-coupled phonons share a low-energy damping scale}\label{sec:broadening}

To find what limits the lifetime of the mode, we compare the two spectroscopies: its thermal decay either is a property of the collective mode alone or reflects a relaxation scale shared with the lattice vibrations that couple to the CDW. Between 9 and \SI{50}{K}, the damping-equivalent width of the amplitude mode, $2\Gamma/2\pi c$, increases from 3.2 to \SI{7.3}{cm^{-1}}, comparable to the broadening of f and d by 4.9 and \SI{2.6}{cm^{-1}} over the same range, whereas h does not broaden (Figure~\ref{fig:pp}f). The widths of the amplitude mode, d and f follow an activated form $w_0+A\exp(-E/k_{\mathrm{B}} T)$ with a common activation energy $E=6.6\pm0.7$~\si{meV}. Separate energies of $5.3\pm1.8$, $8.6\pm2.4$ and $6.4\pm0.8$~\si{meV} for the amplitude mode, d and f do not describe the data significantly better ($F$ test, $p=0.57$). The common energy changes only from $7.6\pm1.1$ to $6.6\pm0.7$~\si{meV} when the upper limit of the fitted temperature range is raised from 40 to \SI{50}{K}. Mode h shows no activated term ($A=-2.9\pm1.7$~\si{cm^{-1}}, compared with 15 and \SI{23}{cm^{-1}} for d and f). A Bose occupation of an excitation near \SI{5.5}{meV} describes the data equally well, whereas a common power law describes them less well and a linear temperature dependence is strongly disfavored (Supporting Information).

The damping of the amplitude mode, measured in the time domain, and the broadening of the CDW-coupled phonons d and f, measured in the frequency domain, therefore share one energy scale, which h does not show: the scale belongs to the excitations that couple to the CDW. Its energy, 5 to \SI{7}{meV} in the two descriptions, is a factor of three to ten smaller than the CDW gap energies resolved by photoemission \cite{Zhang2025} and comparable to the thermal energy at the CDW temperature, about \SI{5}{meV}. Two decay channels can produce such a scale: scattering by quasiparticles thermally excited where the gap is small, around the gapless point $\bar{\mathrm{B}}$ \cite{Zhang2025}, in numbers that increase as the order weakens on warming \cite{Hu2015}, and decay into thermally populated low-energy bosons. The activated and the Bose form describe the widths equally well, so that either channel, or both, can carry the common scale. The agreement of the damping and broadening scales does not, by itself, establish a common microscopic decay channel.

The thermal damping of the collective mode is therefore governed by low-energy excitations well below the principal gap of the CDW. With the common activation energy, the thermal contribution to the damping of the mode is negligible below about \SI{15}{K}, and thus throughout the superconducting state.

\subsection{Chemical control of competing orders through distinct coherence scales}\label{sec:model}

In ZrTe$_3$, dilute substitution raises the diamagnetic onset to more than three times the bulk transition temperature of the parent but lowers the CDW temperature by only about one tenth. One Se per 200 Te atoms produces macroscopic superconducting shielding at \SI{3}{K}, a temperature at which pristine single crystals superconduct only in filaments, while the CDW retains the \SI{8.1}{nm} period of the parent, its gap signatures and a coherent amplitude mode. Imaging and calculations indicate that the substituent preferentially occupies the Te chains that carry the CDW, where it changes the calculated interatomic distances of its chain by about \SI{0.2}{\angstrom}. The substitution thus shifts the balance between the competing orders without removing either of them.

The scales of the CDW form two groups. Its local scales lie well above the ordering temperature: the weak-coupling mean-field equivalent of the gap is 120 to \SI{340}{K}, and the CDW-coupled phonons begin to narrow between 100 and \SI{130}{K}. Its collective scales follow the ordering temperature: the softening scale of the amplitude mode and the CDW temperature are lowered by about one tenth relative to the parent, and the common energy scale of the damping, 5 to \SI{7}{meV} or 60 to \SI{80}{K}, is comparable to them. Along the series, the resistive CDW anomaly vanishes near $x=0.03$ while local CDW signatures persist \cite{Zhu2016,Hoesch2019}, as expected when impurities pin the phase of a quasi-one-dimensional CDW \cite{ImryMa1975,FukuyamaLee1978,LeeRice1979}; Se places such pinning centers on the chains themselves. The collective properties of the CDW thus appear most susceptible to chemical perturbation, even where its gap remains well above the mean-field value. On the surface, the phase of the CDW remains correlated over at least four to six periods along the chains, in the manner expected for weak collective pinning (Section~\ref{sec:dft}). A direct comparison of the correlation length and of the equilibrium amplitude of the order parameter with the parent awaits diffraction and imaging of pristine crystals.

In a homogeneous, partially gapped metal, a reduction of the CDW temperature by one tenth raises the superconducting transition temperature by a fraction of only 0.05 to 0.06. In the description of Bilbro and McMillan \cite{Bilbro1976},
\begin{equation}
 T_{\mathrm{c}}^{1-n}T_{\mathrm{CDW}}^{n}=T_{\mathrm{c0}},
 \label{eq:BM}
\end{equation}
where $n$ is the effective fraction of the density of states gapped by the CDW and $T_{\mathrm{c0}}$ the transition temperature without it, the parent values $T_{\mathrm{CDW}}=\SI{63}{K}$ and $T_{\mathrm{c}}=\SI{1.22}{K}$ give $n$ of 0.33 to 0.37 for $T_{\mathrm{c0}}$ between \SI{4.4}{K}, the value reached in the series once the resistive anomaly has vanished \cite{Zhu2016}, and an illustrative \SI{5.2}{K}. At $x=0.04$, a composition without a resistive CDW anomaly at which the bulk transition is near \SI{4.4}{K}, the Sommerfeld coefficient is \SI{3.4}{mJ.mol^{-1}.K^{-2}} \cite{Zhu2016}. With this value as an approximate reference, the coefficient of the parent, 2.15 to \SI{2.23}{mJ.mol^{-1}.K^{-2}} \cite{Yamaya2012}, is lower by a fraction of 0.34 to 0.37, close to the effective gapped fraction from Equation~(\ref{eq:BM}) (Supporting Information). The agreement supports the magnitude of the estimate; a quantitative identification of the two fractions would in addition have to account for changes of the electronic mass renormalization and for the CDW gap that persists at $x=0.04$ \cite{Hoesch2019}.

Within Equation~(\ref{eq:BM}), $T_{\mathrm{c}}$ rises with a lower $T_{\mathrm{CDW}}$, a higher $T_{\mathrm{c0}}$ or a smaller $n$; phase coherence between superconducting regions is not part of this homogeneous description. At constant $n$ and $T_{\mathrm{c0}}$, $T_{\mathrm{c}}(x)/T_{\mathrm{c}}(0)=[T_{\mathrm{CDW}}(0)/T_{\mathrm{CDW}}(x)]^{n/(1-n)}$, with $n/(1-n)$ of 0.48 to 0.58, so that any CDW temperature within the CDW-related interval of 50 to \SI{60}{K} raises $T_{\mathrm{c}}$ only to 1.25 to \SI{1.40}{K}, and the \SI{45}{K} CDW temperature of the $x=0.01$ crystal of ref.~\cite{Zhu2016} gives 1.4 to \SI{1.5}{K}, whereas \SI{3.5}{K} was measured for that crystal. The reduction of the CDW ordering temperature by one tenth therefore cannot by itself account for the superconducting enhancement within a homogeneous partial-gapping model. The transition temperature without the CDW would have to rise well beyond the values reached in the series: at the gapped fraction of the parent and $T_{\mathrm{CDW}}=\SI{55}{K}$, $T_{\mathrm{c0}}$ would have to be 7.3 to \SI{8.3}{K} to give the observed temperature of half shielding, \SI{2.78}{K}, and 9.4 to \SI{10.5}{K} to give the onset; these values are 1.7 to 2.4 times the \SI{4.4}{K} that the series reaches once the resistive CDW anomaly has vanished \cite{Zhu2016}. Nonmagnetic scattering alone does not suppress conventional isotropic pairing \cite{Anderson1959}, and thermal conductivity finds nodeless superconducting gaps at $x=0.044$ and 0.051 \cite{Cui2016}; the substituent may also change the electronic structure and the electron-phonon coupling, but a stronger pairing interaction alone is unlikely to account for the observed shielding. The remaining quantity is the gapped fraction, which at $T_{\mathrm{CDW}}=\SI{55}{K}$ would have to decrease to between 0.15 and 0.21 for half shielding and to between 0.04 and 0.10 for the onset, at a composition at which the CDW gap is still resolved (Figure~\ref{fig:stm}d) \cite{Zhang2025}.

\begin{figure}[!htbp]
\centering
\includegraphics[width=\linewidth]{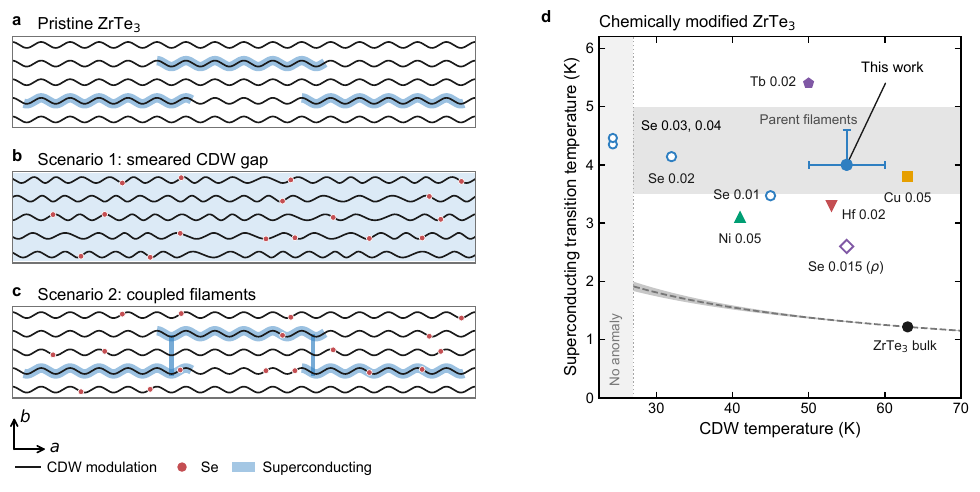}
\caption{\label{fig:scenarios} Two scenarios for the enhanced superconductivity, and the transition temperatures of chemically modified ZrTe$_3$. a to c) Hypothetical configurations of the Te chains near \SI{3}{K}, a temperature at which pristine crystals superconduct only in filaments (schematic, not to scale). The CDW on each chain is drawn as the modulation $1+A\cos(qs+\phi)$ with a period $2\pi/q$ of \SI{8.1}{nm}, where $s$ is the position along the chain; blue: superconducting regions. a) Pristine ZrTe$_3$: the phase $\phi$ is the same on all chains, and superconductivity is confined to weakly coupled filaments. b,c) Se content $x=0.015$, with Se on the chains about once every five CDW periods along each chain, assuming exclusive chain-site occupation (dots). b) Scenario 1, smeared CDW gap: the phase of the CDW is disordered on short length scales (domain size illustrative), which returns part of the gapped states to the Fermi level, and a superconductor whose coherence length exceeds the defect spacing averages over these states. c) Scenario 2, coupled filaments: the CDW retains its period, a robust modulation amplitude and phase correlations over several periods, as observed, and superconducting filaments like those of the parent are coupled across the chains (vertical blue links: hypothetical interfilament coupling). The two scenarios are not mutually exclusive. d) Superconducting transition temperature versus CDW temperature of chemically modified ZrTe$_3$: Se series \cite{Zhu2016} (open circles; compositions without a resistive CDW anomaly in the strip at the left), resistive transition of an independent crystal of nominal composition $x=0.015$ \cite{Zhang2025} (diamond), this work (filled circle; horizontal bar: CDW-related interval of 50 to \SI{60}{K}, bounded by the measured temperatures and not the uncertainty of a transition temperature; vertical bar: range of the diamagnetic onset), Cu \cite{Zhu2011}, Ni \cite{Lei2011} and Tb \cite{deFaria2024} intercalation, Hf substitution \cite{Nogueira2026}, and the bulk transition of the parent. Dark band and dashed line: Equation~(\ref{eq:BM}) at the gapped fraction of the parent, $n=0.33$ to 0.37 for $T_{\mathrm{c0}}$ between 4.4 and \SI{5.2}{K}, close to the fraction of 0.34 to 0.37 estimated from the Sommerfeld coefficients of the parent and of $x=0.04$ \cite{Yamaya2012,Zhu2016}. Gray band: onset of the resistive, filamentary transition of the parent \cite{Yamaya2012,Tsuchiya2017,Nomura2021}. The temperatures were obtained with different probes and criteria; the Se contents of the Zhu series \cite{Zhu2016} and of this work are measured values, whereas that of Zhang et al.\ \cite{Zhang2025} is nominal.}
\end{figure}

Across chemically different modifications of ZrTe$_3$, the superconducting transition temperatures cluster near the temperature range of the filamentary transition of the parent, although the CDW temperatures range from that of the parent to the absence of a resistive CDW anomaly (Figure~\ref{fig:scenarios}d). Along the Se series, the bulk transition rises toward this range and remains there, near \SI{4.4}{K}, once the resistive anomaly has vanished \cite{Zhu2016}. Cu intercalation gives \SI{3.8}{K} without a resolved shift of the CDW transition \cite{Zhu2011}, Ni intercalation \SI{3.1}{K} with the transition lowered to \SI{41}{K} and a largely unchanged CDW gap \cite{Lei2011,Ganose2018}, and Tb intercalation an onset of \SI{5.4}{K} with the transition near \SI{50}{K} \cite{deFaria2024}, while for Hf substitution the reports range from an intact or strengthened CDW without superconductivity \cite{Zhu2016,Liu2022} to a weakened CDW with superconductivity near \SI{3.3}{K} \cite{Nogueira2026}. These transition temperatures, obtained with different probes and criteria, are about two to four times the 1.2 to \SI{1.6}{K} that Equation~(\ref{eq:BM}) gives at the gapped fraction of the parent. This convergence suggests that the superconducting temperature scale is inherited from the parent, whose filaments already reach it, whereas the chemical modification determines the spatial extent of this superconductivity in the crystal.

Because a fixed gapped fraction cannot account for the enhancement, two scenarios remain in which dilute chain substitution can promote superconductivity; they are not mutually exclusive (Figure~\ref{fig:scenarios}a to c). In the first, disorder smears the CDW gap and returns gapped states to the Fermi level, as in the pseudogap regime of a quasi-one-dimensional CDW \cite{LeeRiceAnderson1973}, and a superconductor whose coherence length exceeds the defect spacing averages over these states. The second scenario, coupled filaments (Figure~\ref{fig:scenarios}c), starts from the filaments. In the parent, superconductivity associated with the chains forms above the bulk transition temperature only in weakly coupled filaments, whose position relative to the CDW is not known. If the substitution couples these filaments, for instance through Josephson coupling across the chains, the bulk transition, limited by superconducting phase coherence rather than by pairing \cite{EmeryKivelson1995}, approaches the onset temperature of the filamentary transition without a return of gapped states to the Fermi level. A weaker interchain coherence of the CDW or a higher conductivity across the chains would strengthen this coupling. In a stripe-ordered cuprate, irradiation has been proposed to raise the bulk transition in the same way, by restoring the Josephson coupling between the planes \cite{Leroux2019}. The convergence in Figure~\ref{fig:scenarios}d is common to both scenarios, because the transition temperature without the CDW in the first and the onset temperature of the filamentary transition in the second lie in the same range.

The evidence at this composition points to the second scenario. The diamagnetic onset is within the temperature range of the filamentary transition of the parent and 0.3 to \SI{0.6}{K} above the weak-coupling BCS temperature of the tunneling gap, 3.4 to \SI{3.7}{K}, which lies at the lower edge of that range. The similar upper-critical-field anisotropies at $x=0.04$ \cite{Zhu2016} and in the filaments of the parent, but not in its bulk state \cite{Nomura2021}, suggest that the enhanced superconductivity derives from the filaments, which Nomura et al.\ place on the quasi-one-dimensional sheets of the chains that Se preferentially occupies; the two studies use different criteria for the upper critical field.

The first scenario, by contrast, requires a large return of gapped states, of which the CDW shows little sign. With the Sommerfeld coefficient at $x=0.04$ as a reference, Equation~(\ref{eq:BM}) describes the parent and $x=0.04$ by a similar transition temperature without the CDW, close to the onset of the filamentary transition, and by different gapped fractions. At $x=0.015$, about half of the states gapped in the parent would have to return to the Fermi level for half shielding, and three quarters to nine tenths for the onset (Supporting Information). The CDW at this composition retains the period of the parent and a gap well above its mean-field value, and its ordering temperature and the softening scale of its amplitude mode are lowered by only about one tenth. In the STM images, the phase of the CDW remains correlated over at least four to six periods along the chains, the direction in which the gapped electrons propagate, and regions in which the modulation amplitude is below half of its mean occupy at most about one tenth of the surface, with no measurable suppression at the defects. These observations leave little room for a return of states through an extensive loss of the modulation in real space. The route that remains is a redistribution of spectral weight by scattering at the defects or by changes of the momentum-dependent gap; photoemission at this composition shows no band folding and does not resolve such a redistribution \cite{Zhang2025}. Coupling of superconducting filaments like those of the parent explains, without such a recovery of spectral weight, why the diamagnetic onset lies within the temperature range of the filamentary transition of the parent. At higher Se content, the larger Sommerfeld coefficient suggests a greater contribution from a recovery of low-energy spectral weight, so that both mechanisms may contribute, with weights that depend on the composition.

A spread of the Se content, with shielding in Se-rich regions and CDW signatures in Se-poor ones, finds no support in the STM images of three surface regions: the defect densities agree within about one tenth of their mean and correspond to $x$ between 0.011 and 0.014 if all defects are Se, close to the bulk value from X-ray fluorescence, with no region of substantially lower defect density. For the slope of the transition temperature versus $x$ in the series \cite{Zhu2016}, this range of $x$ corresponds to only about \SI{0.2}{K} (Supporting Information), whereas the shielding rises from one tenth to nine tenths of its \SI{1.8}{K} value over \SI{1.1}{K}. Magnetization and time-resolved reflectivity on the same crystal establish enhanced superconducting shielding and collective CDW dynamics, and tunneling on a crystal of the same composition shows signatures of both orders. Determining the relation of the two orders on the microscopic scale is the next step, and here the two scenarios differ: a return of gapped states to the Fermi level requires a substantial increase of the low-energy density of states already at dilute substitution, whereas coupled filaments allow a nearly unchanged local pairing scale together with a large increase of the superconducting phase stiffness. The composition dependence of the low-energy density of states and of the phase stiffness, together with spatially resolved spectra of the superconducting gap relative to the defects and to the phase of the CDW, would separate the two contributions and show how the two orders couple in equilibrium.

These results suggest that dilute chemical substitution strengthens superconductivity most effectively in materials that combine three features: inequivalent substitution sites with different electronic roles, a competing order whose local correlations persist after the loss of its long-range coherence, and superconductivity that develops locally above its bulk transition. ZrTe$_3$ shows all three: the chain sites that carry the CDW are favored by 0.36 to \SI{0.39}{eV} over the apex site, twice the CDW gap exceeds the weak-coupling mean-field value for the ordering temperature by a factor of 2 to 6, and filamentary superconductivity appears at three to four times the bulk transition temperature. The choice of substitution site affects superconductivity in other families as well: in bismuth cuprates, disorder on the Sr site outside the CuO$_2$ planes lowers the superconducting transition temperature \cite{Eisaki2004}, and in the kagome metal CsV$_3$Sb$_5$, in which a CDW coexists with superconductivity, Sn substitutes preferentially on the Sb site in the kagome plane, suppresses the CDW and produces two superconducting domes \cite{Oey2022}. By contrast, in 2H-NbSe$_2$, the CDW gap also persists above the ordering temperature \cite{Chatterjee2015}, but superconductivity is conventional, so that pairing and phase coherence develop at the same temperature \cite{EmeryKivelson1995}, and suppressing the long-range CDW changes the superconducting transition only marginally \cite{Cho2018}.

The Se-substituted crystal, superconducting below about \SI{4}{K}, retains a coherent CDW amplitude mode at \SI{0.5}{THz}, with a quality factor of about 5 at \SI{9}{K} and a thermal contribution to its damping that is negligible below about \SI{15}{K}, so that one crystal combines macroscopic superconducting shielding with an optically addressable collective mode of the competing order. The mode energy is about twice the pair-breaking energy $2\Delta$ measured by tunneling, a ratio comparable to that of 2H-NbSe$_2$, whose CDW amplitude mode lies at two to three times $2\Delta$ and, through its coupling to the condensate, gives rise to a superconducting amplitude mode below $2\Delta$ \cite{Measson2014,Grasset2018}. Such a coupling can be tested here with excitation that leaves the condensate intact (Section~\ref{sec:trr}). With a unidirectional CDW on chains and an amplitude mode whose optical signal is strongest for probe light polarized along the chains \cite{Yue2023}, Se-substituted ZrTe$_3$ is also a candidate for thin crystals and heterostructures \cite{Geremew2018,Wang2023}, in which ultrafast optical probes already resolve exciton diffusion and interlayer charge transfer \cite{Rieland2024,Wagner2025}.

\FloatBarrier
\section{Conclusion}

One Se per 200 Te atoms in ZrTe$_3$ produces diamagnetism below about \SI{4}{K} and substantial superconducting shielding at \SI{3}{K}, where pristine single crystals show only filamentary superconductivity. Atomic-scale imaging and first-principles calculations indicate preferential substitution on the Te chains that carry the CDW. Despite calculated changes of about \SI{0.2}{\angstrom} in the interatomic distances of the substituted chain, the CDW retains its period and its gap signatures, remains phase correlated over several periods and shows no measurable suppression at individual defects at a resolution of about \SI{5}{nm}. The same crystal that shows the enhanced shielding hosts a coherent \SI{0.5}{THz} amplitude mode whose softening scale is lowered by only about one tenth, and the damping of this mode and the broadening of two CDW-coupled phonons share an energy scale of 5 to \SI{7}{meV}, well below the principal CDW gap energies. Within a homogeneous partial-gapping model, the reduction of the CDW ordering temperature alone cannot account for the enhanced superconductivity. The proximity of the diamagnetic onset to the filamentary transition of the parent and the persistence of a phase-correlated CDW point to improved coupling of superconducting filaments like those of the parent, with a possible contribution from a recovery of spectral weight. These results identify dilute substitution on the sublattice hosting a competing order as a route to strengthen superconductivity while that order retains its spatial correlations and its collective dynamics. This route is expected to be most effective in materials that combine inequivalent substitution sites, local correlations of the competing order above its ordering temperature, and superconductivity that develops locally above its bulk transition.

\section{Experimental Section}

\textit{Crystals:} Single crystals of ZrTe$_{2.985}$Se$_{0.015}$, grown by chemical vapor transport, were obtained commercially from HQ Graphene (Groningen, The Netherlands), which confirmed the Se content by X-ray fluorescence after growth. Magnetization and time-resolved reflectivity were measured on the same crystal.

\textit{Magnetometry:} A \SI{3.07}{mg} crystal, mounted with GE varnish on a quartz holder, was measured in a Quantum Design MPMS3 in vibrating-sample mode with the field in the plane of the crystal. Zero-field-cooled (ZFC) data were taken on warming after cooling in zero field, and field-cooled (FC) data on cooling in the field. ZFC sweeps were recorded in fields between 10 and \SI{10000}{Oe}, an FC sweep at \SI{10}{Oe}, and a magnetization loop at \SI{1.8}{K}. The volume susceptibility was calculated with the crystallographic density of \SI{6.79}{g.cm^{-3}}.

\textit{Scanning tunneling microscopy and spectroscopy:} Measurements were performed at the Peter Gr\"unberg Institute (PGI-3), Forschungszentrum J\"ulich, in a commercial Scienta Omicron Polar instrument at \SI{\sim1.4}{K}.
To prepare clean surfaces, the crystal was glued onto a standard sample plate using conductive epoxy (Epo-Tek EJ2189-LV) and cleaved in ultra-high vacuum at room temperature using Kapton tape.
Normal-metal tips were prepared by indentation into a Ag(111) surface until showing a flat density of states. Superconducting Nb tips were prepared by pulling apart a Nb wire inside the STM vacuum chamber \cite{Marques2023}.
Topographs were recorded in constant-current mode at the sample biases and setpoint currents given in the respective figure captions. 
$dI/dV$ spectra were acquired using standard lock-in detection with the feedback loop open. The lock-in was set to $727\rm\,Hz$ and peak-to-peak modulation amplitude $V_{\rm mod}=2\rm\,mV$ for Fig.~2d and $V_{\rm mod}=100\rm\,$\textmu V for Fig.~2e.

\textit{Raman spectroscopy:} Spectra were recorded at temperatures between 5 and \SI{300}{K} in parallel polarization with an excitation wavelength of \SI{532}{nm} and an incident power of \SI{0.9}{mW}. The quoted temperatures are those of the sample holder; laser-induced heating was not calibrated. After subtraction of the detector offset and division by the Bose factor, the spectra between 20 and \SI{250}{cm^{-1}} were fitted with five Lorentzian lines, a Fano profile for the line near \SI{110}{cm^{-1}}, an overdamped electronic continuum, a constant background and the tail of the laser line.

\textit{Time-resolved reflectivity:} Pump (\SI{650}{nm}) and probe (\SI{950}{nm}) pulses of \SI{150}{fs} duration at a repetition rate of \SI{150}{kHz} were focused to spot diameters of about \SI{400}{\micro m} (pump) and \SI{200}{\micro m} (probe). The probe pulses were generated by focusing the \SI{1450}{nm} pulses into a sapphire crystal to produce a white-light continuum, which was subsequently spectrally filtered using a bandpass filter centered at \SI{950}{nm} with a bandwidth of \SI{40}{nm}. The reflectivity change was recorded with lock-in detection. Temperature series at 0.35 and \SI{0.4}{mW} and pump-power dependence series at 3 and \SI{9}{K} were recorded. At \SI{0.4}{mW}, the incident pump fluence averaged over the pump spot is \SI{2.1}{\micro J.cm^{-2}} (Supporting Information). Transients were described by the sum of two exponential decays, a step at time zero for the part of the signal that persists beyond the measured delay range and, when supported by the Bayesian information criterion, one damped cosine, all convolved with a Gaussian instrument response; in the \SI{12}{ps} scans of the low-temperature and pump-power series, the step could not be separated from the slow decay and was omitted. Uncertainties are moving-block residual-bootstrap intervals.

\textit{Analysis of widths and frequencies:} The widths of the amplitude mode and of modes d and f up to \SI{50}{K} were fitted jointly by weighted least squares with $w_0+A\exp(-E/k_{\mathrm{B}} T)$, with a common $E$ and separate $w_0$ and $A$, and compared with a Bose occupation, a power law and a linear dependence using the corrected Akaike information criterion; the amplitude-mode frequencies of this crystal and of the parent \cite{Yue2023} were fitted with $f_0\{\tanh[1.74(T^*/T-1)^{1/2}]\}^p$ for $p=1$ and $p=1/2$.

\textit{Defect structures and STM simulations:} Substitution energies and relaxed geometries were obtained with Quantum ESPRESSO \cite{QE2009,QE2017} using PBE+$U$ with $U=\SI{4.0}{eV}$ on the Te $5p$ states of the defect cells (\SI{4.4}{eV} in the pristine reference cell), GBRV ultrasoft pseudopotentials \cite{GBRV2014}, kinetic-energy cutoffs of 35 and \SI{350}{Ry} for the wave functions and the charge density, and 39 irreducible $k$ points for Se on Te2 and Te3 and 260 for the other defect cells, in a $2\times3\times1$ supercell (48 atoms). Constant-current images were simulated in the Tersoff-Hamann approximation \cite{TersoffHamann1985}; the simulated heights were taken from the calculated images.

\textit{Unfolded electronic structures:} The parent cell and the four defect cells were recalculated with identical settings: $U=\SI{4.0}{eV}$ on the Te $5p$ states for all five cells, the cutoffs above, Marzari-Vanderbilt smearing of \SI{0.01}{Ry}, a $6\times5\times6$ $k$ mesh for the self-consistent calculations and a common fixed cell (relaxed for the pristine structure) with the atomic positions relaxed for each of the defect cells. Bands on a $32\times32$ mesh of the primitive $k_z=0$ plane were unfolded with BandUPpy \cite{BandUPpy2026,IrRep2022,Medeiros2014,Medeiros2015}, and the spectral function at the Fermi level, with energies relative to the Fermi level of each cell, was evaluated with Gaussian broadening of 100 to \SI{200}{meV}.

\section*{Supporting Information}
Supporting Information is available from the Wiley Online Library or from the author.

\section*{Acknowledgements}
The authors acknowledge financial support from the Deutsche Forschungsgemeinschaft (DFG) through Project No.\ 277146847, CRC\,1238, \textit{Control and Dynamics of Quantum Materials} (Subproject B05). The authors acknowledge support from the Deutsche Forschungsgemeinschaft (DFG) via SPP\,2244. This work was supported by DFG grants HE\,9717/3-1 and LO\,715/5-1 (Project No.\ 563196881). Computational work was carried out using the University of Bath High Performance Computing Facility, supported by the EU Horizon 2020 OCRE/GEANT project ``Cloud funding for research.'' The authors thank S.\ Heijligen for performing the magnetization measurements.
F.L. acknowledges funding from Germany’s Excellence Strategy, Cluster of Excellence Matter and Light for Quantum Computing (ML4Q), through an Independence Grant and from the DFG Emmy Noether Programme (Project No.\ 511561801).

\section*{Author Contributions}
H.H.\ conceived and designed the study. O.A.A.\ and D.C.\ performed the time-resolved reflectivity experiments. O.A.A.\ and A.M.\ performed the Raman spectroscopy measurements. O.A.A.\ analyzed the time-resolved reflectivity and Raman data. A.B.\ and F.L.\ performed the scanning tunneling microscopy and spectroscopy measurements and analyzed the corresponding data. D.W.\ performed the density functional theory calculations. H.H.\ and P.H.M.v.L.\ supervised the study. All authors contributed to the discussion and interpretation of the results. H.H., F.L., D.W., and O.A.A.\ wrote the manuscript with contributions from all authors.

\section*{Conflict of Interest}
The authors declare no conflict of interest.

\section*{Data Availability Statement}
The data that support the findings of this study are available from the corresponding authors upon reasonable request.

\end{document}